\documentclass[11pt]{article}

\usepackage[letterpaper,margin=1in]{geometry}
\usepackage{lmodern,microtype,needspace}
\usepackage{amsmath,amssymb,amsthm,mathtools,aliascnt}
\usepackage[dvipsnames]{xcolor}
\usepackage{enumitem,float,xspace,tikz,array}
\floatstyle{boxed}
\newfloat{Problem}{H}{prb}
\newfloat{Protocol}{H}{prt}
\usepackage[colorlinks=true,linkcolor=blue!60!black,citecolor=green!40!black,
            urlcolor=blue!60!black]{hyperref}
\usepackage[capitalise,nameinlink]{cleveref}
\crefname{Protocol}{Protocol}{Protocols}
\crefname{Problem}{Problem}{Problems}

\theoremstyle{plain}
\newtheorem{theorem}{Theorem}[section]
\newaliascnt{lemma}{theorem}
\newtheorem{lemma}[lemma]{Lemma}
\aliascntresetthe{lemma}
\crefname{lemma}{Lemma}{Lemmas}
\newaliascnt{corollary}{theorem}
\newtheorem{corollary}[corollary]{Corollary}
\aliascntresetthe{corollary}
\crefname{corollary}{Corollary}{Corollaries}

\newcommand{\E}{\mathop{\mathbb{E}}}
\newcommand{\abs}[1]{\left|#1\right|}
\newcommand{\norm}[1]{\left\lVert #1\right\rVert}
\newcommand{\cI}{\mathcal{I}}
\newcommand{\cM}{\mathcal{M}}
\newcommand{\cL}{\mathcal{L}}
\newcommand{\cF}{\mathcal{F}}
\newcommand{\cH}{\mathcal{H}}
\newcommand{\vq}{\vec{q}}
\newcommand{\ind}{\mathbf{1}}
\newcommand{\Patrascu}{P\u{a}tra\c{s}cu\xspace}
\newcommand{\titletext}{A Tight Cell-Probe Lower Bound for Dynamic 2D Range Parity}
\hypersetup{pdftitle={\titletext},pdfauthor={Young Kun Ko}}

\title{A Tight Cell-Probe Lower Bound \\ for Dynamic 2D Range Parity}
\author{Young Kun Ko\thanks{Department of Computer Science and Engineering, Pennsylvania State University, University Park, PA, USA. \texttt{ykko@psu.edu}}}
\date{\today}

\begin{document}
\maketitle

\begin{abstract}
In dynamic two-dimensional range parity, a set of points in $[n]^2$ is maintained under insertions, and a query asks whether an axis-parallel rectangle contains an odd number of points. We prove that every zero-error randomized data structure with word size $\Theta(\log n)$ and polylogarithmic amortized insertion time needs $\Omega((\log n/\log\log n)^2)$ expected query time in the cell-probe model. This is tight. The bound comes from a lower bound for dynamic path parity on butterfly graphs, a variant of a problem from Larsen, Weinstein, and Yu [SICOMP'20]. Consequently, the same lower bound also holds for rectangle stabbing parity, range selection and range median.

In seminal work, Larsen [STOC'12 Best Paper] proved a lower bound of this order for weighted range counting, where every point carries a $\Theta(\log n)$-bit weight and a query returns a sum of weights. For parity the answer is a single bit, and the best previous lower bound was $\widetilde{\Omega}(\log^{3/2}n)$, due to Larsen, Weinstein, and Yu [SICOMP'20]. Our bound matches the upper bound of He and Munro [CGTA'14] for counting, and resolves Problem~4 in Thorup's obituary of Mihai \Patrascu [SIGACT News'13].
\end{abstract}

\newpage
\section{Introduction}\label{sec:intro}

How much time can we save in dynamic two-dimensional range counting if we ask for only the last bit of the count?

\begin{Problem}
Initially $P=\emptyset$. Maintain a set $P$ of at most $n$ points in $[n]^2$ under the following operations.
\begin{itemize}[leftmargin=0pt,itemindent=*,nosep]
  \item \emph{Update.} Insert a point into $P$ or delete a point from $P$.
  \item \emph{Query.} Given an axis-parallel rectangle $R$, return $\abs{P\cap R}\bmod 2$.
\end{itemize}
\caption{Dynamic 2D range parity}\label{prob:parity}
\end{Problem}

\noindent In his obituary of Mihai \Patrascu, Thorup~\cite{thorup_mihai_2013} lists five open problems from his last conversations with \Patrascu about the important challenges in data structures. The fourth is dynamic two-dimensional range counting, and \cref{prob:parity} is its decision version. When the points carry weights of $\Theta(\log n)$ bits and a query returns a sum of weights, the seminal lower bound of Larsen~\cite{larsen_cell_2012} shows that $\Omega((\log n/\log\log n)^2)$ query time is necessary when the word size is $\Theta(\log n)$ and the update time is polylogarithmic. Does this remain true when the answer is a single bit (i.e.\ its parity)?

For data structures that never err, we show that it does. Every zero-error randomized data structure for \cref{prob:parity} with word size $\Theta(\log n)$ and polylogarithmic amortized update time needs $\Omega((\log n/\log\log n)^2)$ expected query time, even if the updates are insertions of distinct points. Data structures for counting achieve this query time with polylogarithmic update time~\cite{he_space_2014}, so when the answer must be exact, asking only for the parity gives no asymptotic saving in query time. Following Larsen, Weinstein, and Yu~\cite{larsen_crossing_2020}, we prove the bound for a dynamic problem on butterfly graphs, and obtain it for range parity and three related problems by reductions (\cref{sec:result}).

\subsection{Previous works}\label{sec:background}

\subsubsection{Upper bounds}\label{sec:prev-upper}
Orthogonal range counting is one of the most basic problems in data structures and computational geometry. For the static problem with near-linear space, J\'aJ\'a, Mortensen, and Shi~\cite{jaja_space-efficient_2004} answer a two-dimensional query in $O(\log n/\log\log n)$ time. For the dynamic problem, He and Munro~\cite{he_space_2014} support queries in $O((\log n/\log\log n)^2)$ time and updates in the same amortized time. Returning only the last bit of the count gives the same upper bound for \cref{prob:parity}.

The three related problems of \cref{sec:result} (\cref{tab:problems}) have data structures with the same bounds. Rectangle stabbing parity reduces to range counting by replacing each rectangle with four points at its corners, after shifting each upper endpoint by one. For range selection and range median, Brodal, Gfeller, J{\o}rgensen, and Sanders~\cite{brodal_towards_2011} support queries in $O((\log n/\log\log n)^2)$ time and updates in the same amortized time (\cref{sec:corollaries}).

\subsubsection{Lower bounds}\label{sec:prev-lower}

\paragraph{Static and weighted range counting.}
For the static problem, \Patrascu~\cite{patrascu_lower_2007} proved a cell-probe lower bound that matches the data structure of J\'aJ\'a, Mortensen, and Shi for near-linear space. The first dynamic lower bounds of order $(\log n/\log\log n)^2$ were for weighted range counting, where every point carries an integer weight and a query returns the total weight of the points it dominates. \Patrascu~\cite{patrascu_lower_2007} proved $\max\{t_u,t_q\}=\Omega((\log n/\log\log n)^2)$ when the weights have $\log^{2+\varepsilon}n$ bits.

\paragraph{Larsen's quadratic lower bound.}
In his seminal work, Larsen~\cite{larsen_cell_2012} proved $t_q=\Omega((\log n/\log(wt_u))^2)$ for weights of only $\Theta(\log n)$ bits. This was the highest cell-probe lower bound for any explicit problem at the time. Weinstein and Yu~\cite{weinstein_amortized_2016} extended this bound to amortized update time and to data structures with a very high error probability.

\paragraph{The logarithmic barrier for decision problems.}
The chronogram method of Fredman and Saks~\cite{fredman_cell_1989} gives $\Omega(\log n/\log\log n)$ lower bounds for many dynamic problems. \Patrascu and Demaine~\cite{patrascu_logarithmic_2006} raised the bound to $\Omega(\log n)$, the first bound beyond $\Omega(\log n/\log\log n)$ for a dynamic language membership problem. Larsen's argument needs queries whose answers carry many bits: in weighted range counting both the weight of a point and the answer to a query have $\Theta(\log n)$ bits. For parity a query returns only one bit, so even to recover one word of information from the answers we need $\Omega(\log n)$ queries. \Patrascu believed that dynamic range counting needs $\widetilde{\Omega}(\log^2 n)$ time even in its decision version. As Thorup notes, this would be the first superlogarithmic lower bound for a decision problem~\cite{thorup_mihai_2013}.

\paragraph{Superlogarithmic bounds for decision problems.}
Larsen, Weinstein, and Yu~\cite{larsen_crossing_2020} proved the first superlogarithmic lower bound for a dynamic decision problem: $t_q=\widetilde{\Omega}(\log^{3/2}n)$ for range parity, among other problems. They prove the bound for a dynamic problem on butterfly graphs, in which a query asks for the parity of the labels along given paths, and transfer it by reductions to range parity, rectangle stabbing, range selection and range median. Here they build on \Patrascu~\cite{patrascu_unifying_2011}, who showed that several static geometric problems encode reachability in butterfly graphs. For the butterfly problem itself, they hide the updates of one time interval and turn the data structure into a one-way communication protocol that predicts the answers with a small advantage over random guessing. Larsen and Yu~\cite{larsen_super-logarithmic_2025} later proved $\widetilde{\Omega}(\log^{3/2}n)$ lower bounds for dynamic graph problems such as reachability in directed acyclic graphs.

\paragraph{Verification in multiphase problems.}
Recently, the author proved $\Omega((\log n/\log\log n)^2)$ for \Patrascu's multiphase problem with inner product~\cite{ko_omega_2026}, using a 2.5-round communication game in which Bob verifies a query simulation run by Alice. This was extended to the multiphase problem with disjointness and to many dynamic graph problems~\cite{ko_unconditional_2026}, and to amortized bounds that allow a small constant error~\cite{ko_amortized_2026}. For range parity itself, however, the best lower bound remained $\widetilde{\Omega}(\log^{3/2}n)$. \Cref{sec:inner} explains why verification is not available there.

\subsection{Our results}\label{sec:result}

We work in the cell-probe model with word size $w=\Theta(\log n)$. We write $t_u$ for the amortized update time, so every fixed legal sequence of $m$ updates takes at most $m \cdot t_u$ probes in expectation over the random tape. We write $t_q$ for the expected query time, taking the worst case over legal histories and queries unless an input distribution is specified.

\begin{figure}[t]
\centering
\definecolor{pathA}{RGB}{0,90,160}
\definecolor{pathB}{RGB}{200,90,0}
\definecolor{pathC}{RGB}{0,120,80}
\begin{tikzpicture}[font=\footnotesize]
\begin{scope}[x=0.56cm,y=-1.12cm]
  \foreach \j/\s in {1/1,2/2,3/4}{
    \foreach \c in {0,...,7}{
      \pgfmathtruncatemacro{\b}{mod(int(\c/\s),2)}
      \pgfmathtruncatemacro{\cc}{\c+\s-2*\s*\b}
      \draw[black!35] (\c,\j-1)--(\c,\j);
      \draw[black!35] (\c,\j-1)--(\cc,\j);}}
  \draw[pathA,line width=1.5pt] (5,0)--(4,1) node[pos=0.45,right=1pt] {$e_1$};
  \draw[pathB,line width=1.5pt,dashed] (4,1)--(6,2) node[pos=0.42,above=1pt] {$e_2$};
  \draw[pathC,line width=1.5pt,densely dotted] (6,2)--(2,3) node[pos=0.36,below=2pt] {$e_3$};
  \foreach \j in {0,...,3}{
    \node[anchor=east] at (-0.35,\j) {\scriptsize level $\j$};
    \foreach \c in {0,...,7}{\fill[black!60] (\c,\j) circle (1.3pt);}}
  \foreach \p in {(5,0),(4,1),(6,2),(2,3)}{\fill \p circle (2.2pt);}
  \node[anchor=south] at (5,-0.05) {$x=212$};
  \node[anchor=north] at (2,3.05) {$y=121$};
  \node at (3.5,4.0) {(a)};
\end{scope}
\begin{scope}[shift={(6.0cm,-3.62cm)},x=0.46cm,y=0.46cm]
  \draw[black!25,xstep=1,ystep=1] (0,0) grid (8,8);
  \fill[pathA,opacity=0.22] (5,0) rectangle (6,4);
  \fill[pathB,opacity=0.22] (4,2) rectangle (6,4);
  \fill[pathC,opacity=0.22] (4,2) rectangle (8,3);
  \draw[pathA,line width=1.2pt] (5.07,0.07) rectangle (5.93,3.93);
  \draw[pathB,line width=1.2pt,dashed] (4,2) rectangle (6,4);
  \draw[pathC,line width=1.2pt,densely dotted] (4.1,2.1) rectangle (7.93,2.9);
  \fill (5.5,2.5) circle (2.2pt);
  \node[pathA!80!black] at (5.5,0.55) {$e_1$};
  \node[pathB!80!black] at (4.5,3.5) {$e_2$};
  \node[pathC!80!black] at (7.4,2.5) {$e_3$};
  \foreach \t [count=\i from 0] in {111,112,121,122,211,212,221,222}{
    \node[anchor=east,inner sep=2pt] at (0,\i+0.5) {\tiny\t};
    \node[anchor=north,inner sep=2pt,rotate=0] at (\i+0.5,0) {\tiny\t};}
  \node[anchor=north] at (4,-0.55) {$x$};
  \node[anchor=east] at (-0.95,4) {$y$};
\end{scope}
\node at (7.84cm,-4.48cm) {(b)};
\begin{scope}[shift={(11.35cm,-3.2cm)},x=1cm,y=1cm]
  \fill[black!12] (0.9,0.8) rectangle (2.1,1.9);
  \draw[black!45,dashed] (0.9,1.9)--(0.9,2.9) (2.1,1.9)--(2.1,2.9) (2.1,0.8)--(3.3,0.8) (2.1,1.9)--(3.3,1.9);
  \draw (0.9,0.8) rectangle (2.1,1.9);
  \foreach \p in {(0.9,0.8),(0.9,1.9),(2.1,0.8),(2.1,1.9)}{\fill \p circle (2pt);}
  \node at (1.5,1.35) {$1$};
  \node at (2.7,1.35) {$2$};
  \node at (1.5,2.4) {$2$};
  \node at (2.7,2.4) {$4$};
  \node at (0.4,1.35) {$0$};
  \node at (1.5,0.35) {$0$};
  \draw[black!25] (0,0) rectangle (3.3,2.9);
\end{scope}
\node at (13.0cm,-4.48cm) {(c)};
\end{tikzpicture}
\caption{(a) The butterfly of degree $2$ and depth $3$, with the path from the source $x=212$ to the sink $y=121$. (b) All queries $(x,y)$, with the strings in lexicographic order on both axes. The queries whose path uses a given edge form a rectangle. The query from (a) lies in exactly the rectangles of the edges $e_1,e_2,e_3$ on its path. (c) How many corners of a rectangle a query dominates. The number is odd exactly inside the rectangle.}\label{fig:butterfly}
\end{figure}
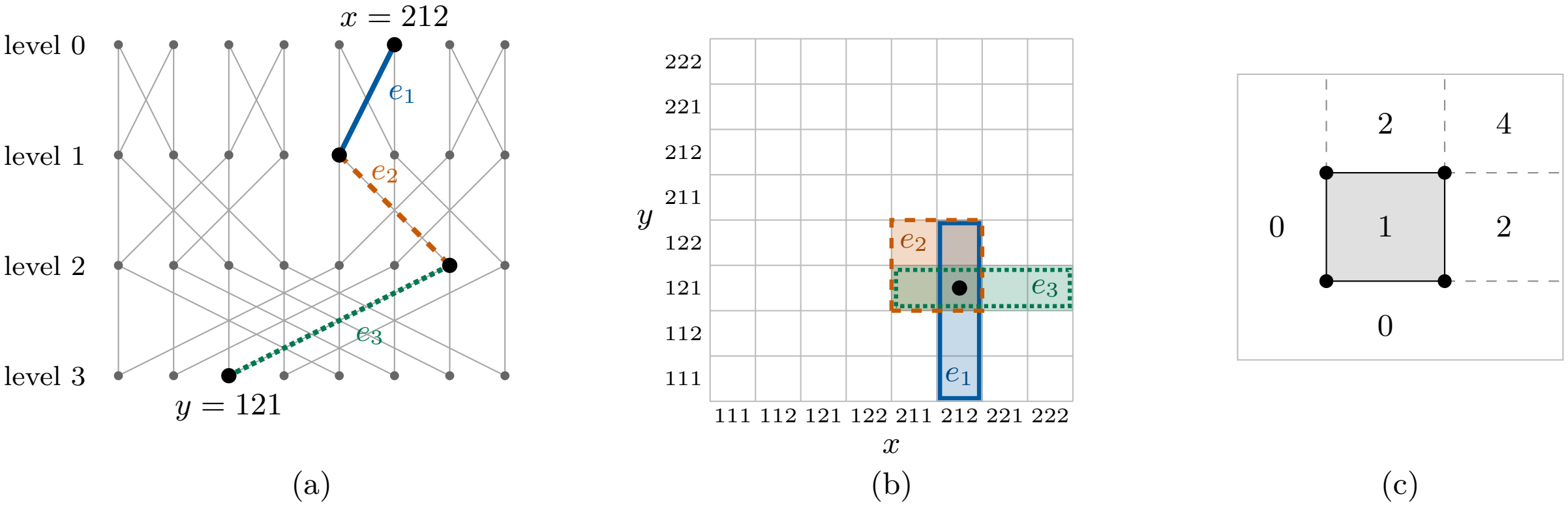

\paragraph{Main result: path parity on butterflies.}
The \emph{butterfly} of degree $B$ and depth $d$ has levels $0,1,\ldots,d$ with $B^d$ nodes each. A node of level $j$ is a pair $(u,v)$ of strings $u\in[B]^{d-j}$ and $v\in[B]^j$. For every $a,b\in[B]$ there is an edge from the node $(ua,v)$ of level $j-1$ to the node $(u,vb)$ of level $j$. These edges form \emph{layer} $j$. The nodes of level $0$ are the \emph{sources} and those of level $d$ are the \emph{sinks}. There is exactly one path from a source $x\in[B]^d$ to a sink $y\in[B]^d$. It removes the digits of $x$ from the last to the first and writes the digits of $y$ from the first to the last (\cref{fig:butterfly}(a)). In layer $j$ it uses the edge given by the prefixes $x_{1:d+1-j}$ and $y_{1:j}$. The butterfly has $dB^{d+1}$ edges.

\begin{Problem}
Take one butterfly of degree $B$ for each depth $d=1,\ldots,L$. Every edge has a label in $\{0,1\}$, initially $0$. Maintain the labels under the following operations.
\begin{itemize}[leftmargin=0pt,itemindent=*,nosep]
  \item \emph{Update.} Given an edge $e$ and a bit $\beta$, add $\beta$ to the label of $e$ modulo $2$.
  \item \emph{Query.} Given $x,y\in[B]^L$, return the parity of the labels on $L$ paths, namely the path from $x_{1:d}$ to $y_{1:d}$ in the butterfly of depth $d$ for every $d\in[L]$.
\end{itemize}
\caption{Dynamic path parity on butterflies}\label{prob:path}
\end{Problem}

\noindent Larsen, Weinstein, and Yu~\cite{larsen_crossing_2020} introduced this problem under the name ``parity searching in butterfly graphs.'' In their version an update assigns a label, and every label is assigned at most once. Our main theorem is a lower bound for \cref{prob:path}, where a label may change many times, and every other bound in this paper is derived from it.

\Needspace{10\baselineskip}
\begin{theorem}[Main theorem]\label{thm:main}
For every fixed $C\ge1$ and all sufficiently large $n$, there are $B=(\log n)^{\Theta(1)}$ and $L=\Theta(\log n/\log\log n)$ for which the butterflies in \cref{prob:path} have at most $n$ edges in total and the following holds. There is a distribution on sequences of at most $n$ updates followed by one query, independent of the data structure, such that every zero-error randomized cell-probe data structure for \cref{prob:path} with $w=\Theta(\log n)$ and $t_u\le w^C$ satisfies
\[
             t_q=\Omega\!\left(\left(\frac{\log n}{\log\log n}\right)^2\right).
\]
\end{theorem}

\noindent The constants depend only on $C$ and on the constants in the model. \Cref{sec:model} fixes the model, and \cref{thm:dist} is the distributional form that we prove. The bound is tight. The trivial data structure keeps every label in its own cell, so an update takes two probes and a query reads the $L(L+1)/2=\Theta((\log n/\log\log n)^2)$ labels on its paths. Both updates and queries may be fully adaptive. Our argument uses exactness in an essential way (see \eqref{eq:target}), and the case of bounded error remains open.

\paragraph{Corollary I: range parity.}
A \emph{dominance query} at $(x,y)$ asks for the parity of the number of points in $[1,x]\times[1,y]$. If we order the strings in $[B]^L$ lexicographically, the queries whose path uses a given edge form a half-open rectangle~\cite{patrascu_unifying_2011}. A query dominates an odd number of corners of this rectangle exactly when it lies inside (\cref{fig:butterfly}(b,c)). So we can add one to a label by inserting four points, as in~\cite{larsen_crossing_2020}.

\begin{corollary}[Range parity]\label{cor:parity}
For every fixed $C\ge 1$ and all sufficiently large $n$, there is a distribution on sequences of distinct insertions in $[n]^2$ followed by one dominance query, independent of the data structure, such that every zero-error randomized cell-probe data structure with $w=\Theta(\log n)$ and $t_u\le w^C$ satisfies $t_q=\Omega((\log n/\log\log n)^2)$.
\end{corollary}

\noindent In particular, the optimal $\max\{t_u,t_q\}$ for \cref{prob:parity} is $\Theta((\log n/\log\log n)^2)$ for zero error: if the update time already exceeds this bound there is nothing to prove, and otherwise \cref{cor:parity} gives the query lower bound. This confirms \Patrascu's prediction for zero-error data structures.

\paragraph{Corollary II: stabbing, selection and median.}
The other problems that Larsen, Weinstein, and Yu reduce from butterflies are listed in \cref{tab:problems}. In range selection and range median the array starts with all entries zero, an update overwrites one entry, and ties may be broken arbitrarily. A median query asks for rank $\lceil(j-i+1)/2\rceil$.

\begin{table}[t]
\centering
\small
\renewcommand{\arraystretch}{1.25}
\begin{tabular}{@{}>{\raggedright\arraybackslash}p{0.17\textwidth}>{\raggedright\arraybackslash}p{0.32\textwidth}>{\raggedright\arraybackslash}p{0.31\textwidth}>{\raggedright\arraybackslash}p{0.1\textwidth}@{}}
\hline
Problem & Update & Query & Upper bound\\
\hline
Range parity & Insert or delete a point in $[n]^2$. & Is the number of points in a rectangle odd? & \cite{he_space_2014}\\
Rectangle stabbing parity & Insert a rectangle with corners in $[n]^2$. & Is the number of rectangles containing a point odd? & \cite{he_space_2014}\\
Range selection & Overwrite an entry of an array $A[0..n-1]$ of integers bounded by a polynomial in $n$. & Return an index in $[i,j]$ holding the $k$th smallest entry of $A[i..j]$. & \cite{brodal_towards_2011}\\
Range median & As for range selection. & Return an index holding a median of $A[i..j]$. & \cite{brodal_towards_2011}\\
\hline
\end{tabular}
\caption{The problems of \cref{cor:parity,cor:others}. For each of them, \cref{thm:main} gives the lower bound $\Omega((\log n/\log\log n)^2)$ on $\max\{t_u,t_q\}$ for zero error, and the data structure in the last column matches it (\cref{sec:corollaries}).}\label{tab:problems}
\end{table}

\begin{corollary}[Stabbing, selection and median]\label{cor:others}
For every fixed $C\ge1$, every zero-error randomized cell-probe data structure with $w=\Theta(\log n)$ and $t_u\le w^C$ has $t_q=\Omega((\log n/\log\log n)^2)$ for each of the following problems.
\begin{enumerate}[nosep,label=(\roman*)]
  \item Rectangle stabbing parity, even if the rectangles are distinct.
  \item Range selection, even if $i=0$ in every query.
  \item Range median.
\end{enumerate}
In \textup{(ii)} and \textup{(iii)} this holds even if a query returns only the parity of the index.
\end{corollary}

\noindent These reductions are well known. They follow Larsen, Weinstein, and Yu, adapted to labels that change many times, and we include them in \cref{sec:corollaries} for completeness.

\subsection{Proof overview}\label{sec:overview}

We outline the proof of \cref{thm:main}. Its setup is due to Larsen, Weinstein, and Yu~\cite{larsen_crossing_2020}. As in their work and in~\cite{ko_omega_2026}, the proof has two layers. The outer layer is the chronogram method, which reduces the theorem to a bound for the updates of a single epoch. The inner layer proves this bound with a one-way communication game. What differs from their proof is how the queries are simulated in this game (\cref{sec:oursim}).

\subsubsection{The outer layer: epochs}\label{sec:outer}
Write $D=\ln n/\ln\ln n$. We consider $\Theta(D)$ disjoint intervals of updates, called \emph{epochs}, and associate each epoch with a butterfly of a different depth. By the chronogram method~\cite{fredman_cell_1989}, there is an epoch for which a query makes only $h=O(t_q/D)$ probes into cells last written in this epoch, in expectation. We hide the bits added to the associated butterfly during this epoch. We order the updates differently from Larsen, Weinstein, and Yu, so that amortized update time suffices (\cref{sec:dist}).

\subsubsection{The inner layer: a one-way game}\label{sec:inner}

\paragraph{Who knows what?}
Hiding the bits of one epoch gives a one-way communication game. Both parties know every added bit except the hidden ones, the time of the query, and the random tape of the data structure. They also share public coins. \emph{Alice's input} is the table $X$ of hidden bits, with one independent uniform bit for each edge of the butterfly. So Alice can compute which cells changed in the epoch, but she does not know the queries. \emph{Bob's input} is a batch of $r$ random queries, drawn independently of $X$. On his own he can compute the memory only up to the start of the epoch. Alice sends one message of at most $k$ bits, where $k$ is the width of the butterfly. Bob then outputs a real number, which should correlate with the product of the answer signs of his $r$ queries.

We count only batches whose queries are well spread over the butterfly, the \emph{disjoint} batches of \cref{sec:butterfly}. They have probability at least $2^{-r}$, so this costs little. Without this restriction, all queries of the batch could lie in a small part of the butterfly whose labels Alice sends in full. Divide the correlation on disjoint batches by the largest absolute value of Bob's output. For a polylogarithmic $W$, this ratio is at most $W^{-\Omega(rD)}$ for every protocol (\cref{lem:butterfly}). We say that a simulation has \emph{cost} $\kappa$ per query if the ratio is $W^{-\kappa r}$. So every simulation has cost $\Omega(D)$. If Bob paid a factor $W^{O(1)}$ only for each probe into a cell last written in the epoch, the cost would be $O(h)$. This would give $h=\Omega(D)$ and hence $t_q=\Omega(D^2)$.

\Needspace{7\baselineskip}
\paragraph{Where does their simulation lose?}
In the simulation of~\cite{larsen_crossing_2020}, Alice sends a random sample of the cells last written in the epoch, together with the cells written later. Bob runs the queries on what he has. If the sample contains all the epoch's cells that the queries probe, he gets the correct answers. This happens with probability $W^{-O(rh)}$, which we could afford, but Bob cannot tell when it happens. A probed cell that is not in his sample may have been written in the epoch and missed. Larsen, Weinstein, and Yu use low-degree Chebyshev polynomials to show that the contents of a small subset of the probed cells already give Bob some advantage. If a second sample misses part of this subset, he outputs a random bit. Up to $\log\log n$ factors, the subset has $\sqrt{t_qh}$ cells per query, so the cost is $\sqrt{t_qh}$ instead of $h$. Since $h=O(t_q/D)$, this gives $t_q=\widetilde{\Omega}(\log^{3/2}n)$.

\paragraph{Why can't Bob verify his simulation?}
For multiphase problems there is a shortcut. In the 2.5-round protocol of~\cite{ko_omega_2026}, the transcript of the simulation goes back to the party who knows which cells changed, and this party can verify it. Here we do not have this luxury. The butterfly bound requires Alice to commit to her message before she learns the queries, so she never sees a transcript. The game still suggests a useful idea. The message sent before the queries are known need not be a sample of cells. It can be an arbitrary function of Alice's input, as long as it is short.

\subsubsection{Our simulation}\label{sec:oursim}

\paragraph{Cancelling the wrong replies.}
Instead of detecting wrong replies, we make their effect cancel in expectation. Suppose a cell contained zero before the epoch. Bob applies the subsequent writes to the pre-epoch memory and still sees zero. We call the word he sees the \emph{old word}, and the actual content of the cell the \emph{true word}. The cell has \emph{changed} if they differ. Let $F_0$ be the result of continuing with the old word and $F_1$ the result of continuing with the true word. If a changed word is sampled with probability $p$, Bob can use the \emph{signed correction}
\[
             F_0+\frac{\ind_{\{\text{changed word sampled}\}}}{p}(F_1-F_0).
\]
Its expectation is exactly $F_1$, and it equals $F_1$ when the word is unchanged. This holds even though a wrong reply may change every subsequent address.
A similar cancellation came up in unpublished discussions with ChatGPT on extending the 2.5-round game of~\cite{ko_omega_2026}.

Cancellation alone is not enough. Applying the signed correction at every sampled change splits the simulation into many runs, which we call \emph{branches}, and Bob's output becomes a signed sum over them. At a split, the branch that uses the true word gets the factor $1/p$, and we say that the probe is \emph{charged} on this branch. The branch that keeps the old word gets the negative factor $1-1/p$, and we call this step a \emph{negative correction}. Splits happen even on branches that the data structure never takes, so the coefficients can pile up on wrong branches. We control them in two ways. Where a change is likely, Bob makes no negative correction. Where it is unlikely, we discard the branches with too many negative corrections.

\paragraph{Likely changes and the cover.}
At each probe we estimate the probability of a change, given the sample records of the earlier probes. Where this estimate is large, Bob does not split. If the cell changed, he continues only if the probe was sampled, and then only with the true word, so the probe is charged. For this Bob must know which of these cells changed, and the list of probes with a large estimate depends on the sample. So Alice first covers all but a few changes on every likely list, by describing a few possible samples (\cref{lem:cover}). At a probe in this cover Bob proceeds in the same way, whether or not the cell changed, so he pays at every visit. A charging argument across the epochs shows that for some epoch a query rarely visits the cover (\cref{sec:charge}). Alice can then afford to send the remaining changes on the realized list. In total, Bob pays only at probes into changed cells and at probes in the cover.

\paragraph{What does Alice send?}
Alice sends a single message before she learns the queries. It contains the final registers, the old words of the cells changed by writes after the epoch, the true words at the probes made by many queries, the description of the cover, and the sampled changes together with the list of remaining likely changes. The cover and this last list are where we use the freedom to send more than a sample. Alice computes both from the hidden bits, and the list also depends on the sample. All of this takes $o(k)$ bits, well within the $k$ bits she is allowed.

\paragraph{Unlikely changes and truncation.}
Bob now splits only at sampled changes whose estimated probability was small. A branch may still make many negative corrections there. Let the \emph{budget} $A$ be the largest number of charged probes that we allow on a branch, and discard every branch with at least $2A$ negative corrections. To show that this changes little, we give a weight $W$ to each negative correction and $1/W$ to each charged probe. Every discarded branch gains a factor of at least $W^A$, so a bound on the weighted sum over all branches bounds the total contribution of the discarded ones. The main point of \cref{lem:weights} is to bound the weighted sum without conditioning on the cover.

\paragraph{Why a batch?}
Finally, Bob needs many queries. Larsen, Weinstein, and Yu already need them, since for a single query a short message can give an advantage of $1/\mathrm{polylog}(n)$. They introduced \emph{meta queries}~\cite[Section~6.2.1]{larsen_crossing_2020}, which ask for the XOR of the answers to a structured set of queries with disjoint paths, and Bob runs the query algorithm on each query of the set. Our batch is also a meta query, since the product of its answer signs is the sign of the XOR of its answers. It consists of $r$ independent random queries instead of a structured set, and Bob simulates them together. If several queries make their $j$th fetch at the same address $a$, Bob gives all of them the same reply. This lets us charge the sampling coin for $(j,a)$ at most once on each branch. A budget of $A=O(rh)$ charged probes then suffices for the batch. So the simulation has cost $O(h)$ per query, and the bound is quadratic.

\Needspace{8\baselineskip}
\subsubsection{The complete argument}\label{sec:complete}
After the preliminaries in \cref{sec:prelim}, which include the communication bound for butterflies, the proof of \cref{thm:main} proceeds in five steps.
\begin{enumerate}[nosep,label=\arabic*.]
  \item \emph{Hiding an epoch} (\cref{sec:dist}). Fix the random tape, place $\Theta(D)$ epochs before a random stop, and give Alice the bits hidden in one of them.
  \item \emph{Alice's message} (\cref{sec:cover}). Before the queries are known, Alice sends the old words, the true words at the probes that many queries make, the cover, and the sampled changes with the list of remaining likely changes, in $k$ bits. A charging argument chooses an epoch whose cover a query rarely visits.
  \item \emph{Cancellation} (\cref{lem:cancel}). Before truncation and the overflow test, Bob's signed estimator has the correct expectation for every history and batch.
  \item \emph{Truncation} (\cref{lem:weights,cor:simulation}). Dropping the branches with many negative corrections keeps Bob's output below $W^{75A}$ and changes its expectation very little.
  \item \emph{The contradiction} (\cref{sec:verify}). If queries were fast, the correlation with $\chi_X(\vq)$ on disjoint batches would exceed the bound in \cref{lem:butterfly}.
\end{enumerate}
\Cref{sec:lean} states what has been formalized in Lean, and \cref{sec:corollaries} gives the reductions for the corollaries.

\paragraph{Preliminary version.}
This is a preliminary version of the paper. The author chose to make the result available now due to the significance of the result and plans to improve the exposition in later versions.

\section{Preliminaries}\label{sec:prelim}

\subsection{Notation}\label{sec:notation}
We use $\log$ for the binary logarithm and $\ln$ for the natural logarithm. Write $[m]=\{1,\ldots,m\}$, and write $x_{1:j}$ for the prefix of length $j$ of a string $x$, with $x_{1:0}$ empty. Throughout, $D=\ln n/\ln\ln n$. For a real random variable $Z$ and $v\ge1$, write $\norm{Z}_{L_v}=(\E\abs{Z}^v)^{1/v}$.

\subsection{The cell-probe model}\label{sec:model}
A probe reads or writes a cell of $w$ bits at an address of $O(w)$ bits, and computation is free. Preprocessing and the random tape are independent of the input. All persistent state outside the cells, including a retained tape position, occupies $O(1)$ words, which we call the \emph{registers}. Both updates and queries may be fully adaptive. We fix the constants in the bounds on the word, address and register lengths throughout.

Fixing the tape gives a deterministic procedure. We view each operation as a decision tree, with a branch for every possible reply to a read. For fixed $n$ the distribution has finite support, and almost surely all its updates terminate simultaneously. Retain their executions and the finite executions of the queries that return an answer. Complete the unused branches arbitrarily for updates and by abort leaves for queries. This preserves the cost of the updates and the event that a query answers within any given number of fetches, even when some queries in \cref{thm:dist} do not terminate. We assume the cost and event statistics are measurable. For the expected lower bound we may assume finite expected query cost, since otherwise the result is immediate.

The Lean statements of \cref{cor:others}(ii) and (iii) consider every finite legal update history (\cref{sec:lean}). There are countably many such histories, so almost surely all operations on them terminate. For a fixed tape only finitely many memory states, register contents and operation arguments occur, and keeping one execution for each reachable combination again gives finite trees.

During a query, cache each word when first read and keep all writes locally. Let $Q$ be the number of distinct addresses whose first access in the query is a read. This simulation fetches exactly $Q$ words from the memory at the start of the query, and $Q$ is at most the number of probes.

\subsection{Butterflies}\label{sec:butterfly}
Let $W$ be a sufficiently large even integer, let $B=W^8$, and let $1\le d\le W$. We use the butterflies of \cref{sec:result} with this degree. The butterfly of depth $d$ has width $k=B^d$. A random query $q=(x,y)$ to it consists of two independent uniform strings in $[B]^d$. We may give each string additional independent uniform digits, which the butterfly ignores. We name an edge by its layer and its two prefixes, so at layer $j\in[d]$ the query uses the edge
\[
                   e_j(q)=(j,x_{1:d+1-j},y_{1:j}).
\]
There are $kB$ edges in each layer and $dkB$ in total. For a table $X$ with one bit per edge, put
\[
           \chi_X(q)=\prod_{j=1}^d(-1)^{X_{e_j(q)}}.
\]

\paragraph{Batches.}
For the communication game take $d$ even. Put $v=W^{14}$ and $r=k/v=W^{8d-14}$. A \emph{batch} $\vq=(q_1,\dots,q_r)$ consists of $r$ independent queries, and $\chi_X(\vq)=\prod_{t=1}^r\chi_X(q_t)$. Thus a batch is a meta query in the sense of Larsen, Weinstein, and Yu~\cite[Section~6.2.1]{larsen_crossing_2020}: $\chi_X(\vq)$ is the sign of the XOR of the $r$ answers. Their meta queries consist of a structured set of queries with disjoint paths, while ours are independent. At each even layer $j$, group the queries by
\[
                     g_j(q)=(x_{1:d+1-j},y_{1:j-2}).
\]
Call a batch \emph{disjoint} if its $r$ groups are distinct at each even layer, and write $\mathcal D$ for this event. There are $k/B=rW^6$ equally likely groups per layer. Thus, for any set $E$ of queries of uniform measure at least $\delta$, where $\delta>0$ is constant,
\begin{equation}\label{eq:dense}
             \Pr[\vq\in\mathcal D,\ q_1,\ldots,q_r\in E]\ge(\delta/2)^r.
\end{equation}
Indeed, expose one query at a time. The earlier queries forbid a fraction at most $(d/2)rB/k=o(1)$ of the next query's choices.

\subsection{A communication game on butterflies}\label{sec:game}
Alice holds a table $X$ of independent uniform bits, one per edge. Bob gets a batch $\vq$, independent of $X$. The parties may use public coins independent of the inputs. Alice sends $k$ bits before Bob gets $\vq$, and Bob outputs a real number $G$. We bound the correlation of $\ind_{\mathcal D}G$ with $\chi_X(\vq)$, that is, the correlation on disjoint batches. On $\mathcal D$ the $r$ paths share no edge, since equal edges at layer $j-1$ or $j$, for even $j$, force equal groups at layer $j$. So $\chi_X(\vq)$ depends on $rd$ distinct bits of $X$. Alice's $k$ bits are only a $1/(dB)$ fraction of the $dkB$ bits of $X$, and she sends them before Bob gets $\vq$. In the proof we compare $v=k/r$ independent batches, and at every even layer a typical query uses an edge that no other batch uses.

\begin{lemma}[Butterfly bound]\label{lem:butterfly}
For any function $\varphi$ of the batch with $\abs{\varphi}\le 1$ that vanishes outside $\mathcal D$,
\[
           \norm{\E_{\vq}\big[\varphi(\vq)\chi_X(\vq)\big]}_{L_v(X)}
                \le W^{-rd/4}.
\]
Consequently, if Bob outputs $G$ of absolute value at most $\Gamma$, then
\begin{equation}\label{eq:upper}
           \abs{\E\big[\ind_{\mathcal D}G\chi_X(\vq)\big]}
                \le \Gamma\,2^r W^{-rd/4}.
\end{equation}
\end{lemma}

\begin{proof}
Since $v$ is even, we may expand the $v$th moment using $v$ independent batches. If an edge occurs an odd number of times, its independent bit gives expectation zero. So we need only bound the probability that all batches are disjoint and every edge used at an even layer occurs at least twice.

Expose all the $x$'s. At layers $j=2,4,\ldots,d$, expose the next two digits $(y_{j-1},y_j)$ of every query in a fixed order. The groups at layer $j$ are known before this exposure. If a batch has a repeated group at this layer, stop the exposure and count no further repeats. Otherwise each query has at most $v-1$ earlier candidates in its group, at most one from each other batch. Its chance of repeating an earlier edge at this layer is at most $v/B^2=W^{-2}$. This estimate uses only digits exposed so far.

Of the $N'=vrd/2$ visits at even layers, at least $N'/2$ must repeat, since an edge visited $m\ge2$ times gives $m-1\ge m/2$ repeats. For any prescribed set of repeat positions multiply the conditional bounds. A union bound gives $2^{N'} W^{-N'}$, whose $v$th root is $(2/W)^{rd/2}\le W^{-rd/4}$.

The conclusion is immediate for $\Gamma=0$. Otherwise fix the coins and set the output to zero on unused messages. Apply the moment bound to $\varphi=\ind_{\mathcal D}G/\Gamma$ for each fixed message. Alice may choose the message as a function of $X$. Bounding the $v$th power of the maximum by the sum over $2^k$ messages costs $2^{k/v}=2^r$ after taking the root. Averaging over the coins proves \eqref{eq:upper}.
\end{proof}

\section{The hard distribution}\label{sec:dist}

In this section we give the parameters and the hard distribution for \cref{thm:main}, and then hide the updates of one epoch, following the outline in \cref{sec:outer}. The distribution is a variant of the one of Larsen, Weinstein, and Yu~\cite{larsen_crossing_2020}. In theirs each epoch updates its own butterfly, each edge once. Here every round updates every depth, and we choose which updates to hide only after fixing a random stopping time. So a data structure with amortized update time cannot arrange to do much more work than average just before the query.

\paragraph{Parameters.}
Fix $C\ge1$, rounding it up to an integer if necessary, and set
\[
        U=2\left\lceil(\ln n)^{2C+4}\right\rceil,\qquad
        W=U^{16},\qquad B=W^8.
\]
Let $H$ be the largest nonnegative integer such that $32(2H+1)B^{4H+2}+1\le n$. Put
\[
        L=2H,\qquad N=\left\lfloor\frac{n-1}{32(L+1)}\right\rfloor,
        \qquad \ell=\lfloor H/16\rfloor .
\]
We use $L$ butterflies and select $\ell$ epochs. Both $L$ and $\ell$ are $\Theta(D)$. Indeed, the defining inequality for $H$ and its failure at $H+1$ give $\ln n=\Theta(H\ln B)$, and $\ln B=\Theta(\ln\ln n)$. In particular $L\le U$ and $8w^C\le U$ for large $n$. Also $N\ge B^{4H+2}$ and $NL=\Theta(n)$. The factor $32$ leaves room for the reduction in \cref{sec:corollaries}.

\paragraph{Updates and query.}
Take one butterfly of each depth $d\in[L]$, with $m_d=dB^{d+1}$ edges. Order its edges lexicographically by the triple in \cref{sec:butterfly}. All labels start at zero. In each of $2N$ rounds, for $d=1,\ldots,L$ in this order, add a fresh independent uniform bit modulo two to the next edge of butterfly $d$, starting at the first edge and cycling through the order. We call these $2NL$ updates the \emph{uninterrupted stream}. The butterflies have $\sum_{d\le L}m_d\le2LB^{L+1}\le N$ edges in total, and $2NL\le n$.

Stop after $\tau$ rounds, where $\tau$ is uniform in $\{N+1,\ldots,2N\}$ and independent of the bits. The data structure learns of the stop only when the query arrives. Independently draw two uniform strings $q=(x,y)$ of length $L$ over $[B]$. At depth $d$ use their first $d$ digits. We want the parity of the labels along these paths over all $L$ depths.

\begin{theorem}[Distributional bound]\label{thm:dist}
Consider a data structure for \cref{prob:path}, and suppose that the expected total number of probes for the $2NL$ updates of the uninterrupted stream is at most $8NLw^C$. Allow the final query to abort, but require that on each input in the support of the distribution above it returns an incorrect bit with probability zero. For every fixed $0<\xi<1$ there is a constant $c>0$, depending only on $C$ and $\xi$, such that for all sufficiently large $n$,
\[
             \Pr[\mbox{\normalfont the query answers and } Q\le cD^2]<\xi .
\]
\end{theorem}

\noindent The expectation for updates is over the bits and the data structure's coins. The probability also includes the stop and the query. The budget is $4w^C$ probes per update, which leaves room for four insertions in \cref{sec:corollaries}.

\begin{proof}[Proof of \cref{thm:main} from \cref{thm:dist}]
If $t_u\le w^C$, the uninterrupted stream takes at most $2NLw^C$ probes in expectation. Take $\xi=1/2$. A query that always answers makes more than $cD^2$ probes with probability at least $1/2$, so its expected cost is at least $cD^2/2$.
\end{proof}

\subsection{Hiding one epoch}\label{sec:epoch}

\paragraph{Fixing the random tape.}
Choose an integer $K\ge2$ with $2/K<\xi$. For large $n$ we have $K\le U$. Put
\[
        T=\left\lfloor\frac{\ell^2}{30000}\right\rfloor,
        \qquad T_*=\left\lfloor\frac{T}{2K}\right\rfloor .
\]
Call a query \emph{fast} if it answers and $Q\le T_*$. Since $T_*=\Theta(D^2)$, it suffices to show that the probability of a fast query is less than $2/K$.

Suppose otherwise. The expected update work is at most $8NLw^C\le NU^2$. Hence the fraction of tapes on which the expected work over the bits exceeds $4NU^3$ is at most $1/(4U)$ by Markov's inequality. Since $1/(4U)<1/K$, we may fix a tape for which the expected work is at most $4NU^3$ and a query is fast with probability at least $1/K$. We also require exactness whenever a bit is returned, simultaneously on the finite input set. Use this same tape for every query and every epoch.

\paragraph{The epochs.}
For $i\in[\ell]$ put
\[
            d_i=8(\lfloor H/8\rfloor+i),\qquad k_i=B^{d_i}.
\]
Then $H<d_i\le L$, $\ell\le d_i/4$, and $k_{i+1}/k_i=W^{64}$. For $d=d_i$, epoch $i$ consists of the $m_d$ rounds immediately preceding the last $m_{d-4}$ rounds up to the stop. In other words, its round numbers are
\[
                 \tau-m_{d-4}-m_d < j \le \tau-m_{d-4}.
\]
These intervals fit since $m_{d-4}+m_d\le 2LB^{L+1}\le N$. They are disjoint since $m_{d-4}+m_d\le m_{d+4}$ for consecutive selected depths.

Fix $i$ and write $d=d_i$ and $k=k_i$. Hide only the bits added at depth $d$ during epoch $i$. These form one complete cycle, so there is one independent uniform bit per edge. Give both parties the stop and all other bits of the uninterrupted stream. Call this information the \emph{exterior}. Conditional on any exterior the hidden table $X$ is still uniform. In the game of \cref{sec:game}, Alice's input is $X$ and Bob's input is a batch of independent queries, drawn independently of the exterior and $X$. Both parties know the exterior and the fixed tape. Removing the known contribution from the answer sign leaves $\chi_X(q)$. Write $\cH$ for the full history, consisting of the exterior and $X$.

\paragraph{What Bob knows.}
Bob can compute the memory $M_0$ just before the epoch. Let $M$ be the true memory at the stop. Apply to $M_0$ the actual writes made strictly after the epoch through the stop, in order, and call the resulting memory $M_{\rm old}$. These writes may depend on $X$. Alice computes
\[
       R_i=\{a:M_{\rm old}(a)\ne M_0(a)\},\qquad
       C_i=\{a:M(a)\ne M_{\rm old}(a)\}.
\]
Every address in $R_i$ was written after the epoch. Every address in $C_i$ was last written in epoch $i$, so the $C_i$'s are disjoint.

Abort the protocol for this epoch if $\abs{R_i}>k/W$ or $\abs{C_i}>kU^{140}$. Otherwise Alice sends the final registers and the pairs $(a,M_{\rm old}(a))$ for $a\in R_i$. This costs $O(w(1+k/W))=o(k)$ bits and gives Bob the old word at every address. An abort is signaled by one bit and gives zero output.

\paragraph{Amortized updates.}
The expected work in any interval of $a$ rounds at a fixed offset from the stop is at most $4aU^3$. Indeed, each round of the uninterrupted computation occurs in at most $a$ such intervals over the $N$ possible stops. The work after the epoch bounds $\abs{R_i}$, and the work in the epoch bounds $\abs{C_i}$. Thus by Markov's inequality the abort probability is at most
\[
       \frac{4m_{d-4}U^3W}{k}+\frac{4m_dU^3}{kU^{140}}
         =\frac{4(d-4)}{U^{365}}+\frac{4d}{U^9}
         \le\frac1{8K}
\]
for large $n$, since $B=U^{128}$ and $d,K\le U$.

\paragraph{Probes.}
Stop a query just before it would make its $(T_*+1)$st fetch. Index a fetch by the pair $u=(j,a)$ of its ordinal and address. We call this pair a \emph{probe} in the rest of the proof. Allow $j\in[T]$, so ordinals above $T_*$ are unused. At fixed $\cH$, let $f_u$ be the probability over $q$ that the actual truncated query makes probe $u$. These frequencies are common to all epochs, even those on which the protocol aborts, and $\sum_u f_u\le T_*$.

On epoch abort set $P=\emptyset$ and send only the abort code. Otherwise Alice publishes all probes with $f_u\ge W^2/k$ and their true words. There are at most $Tk/W^2\le k/W$ such probes. An unpublished probe is \emph{positive} if its address belongs to $C_i$. Write $P$ for the set of all positive probes, including those that no query reaches. On a nonaborting epoch $T\le U^2$ gives
\begin{equation}\label{eq:positive}
                \abs{P}\le T\abs{C_i}\le kU^{142}\le kW^{10}.
\end{equation}
Let $\cI$ consist of the exterior and all of Alice's records so far.

\section{Preparing the sample before the query}\label{sec:cover}

Bob can replace an old word by the true one only if Alice tells him about the change. This section prepares the sample of changes and two records that supplement it. The set $\cM$ covers most of the likely changes and does not depend on the realized sample. The list $\cF$ contains the likely changes that remain. Bob will have to pay at every probe in $\cM$, so \cref{sec:charge} bounds how often a query visits it.

For each epoch we construct the message without seeing the queries. All the records below are sent together with the records of \cref{sec:epoch}. For now assume that the epoch did not abort.

\paragraph{The sample.}
Order all probes by ordinal and then by address. Draw mutually independent public coins, independent of the history, one for each possible pair $(j,a)$. Each coin samples its probe with probability
\[
                 p=W^{-24}.
\]
Ignore the coins of published probes. Alice lists the sampled positives and their true words in $Y$. Write $Y_u$ for the listed word and leave $Y_u$ blank at every unlisted probe. Bob knows the public coins. So if an unpublished probe $u$ was sampled and $Y_u$ is blank, he knows that the old word is correct.

\paragraph{The probability of a change.}
For a possible list $y$, put
\[
        \pi_u(y)=\Pr[u\in P\mid\cI,\ Y_{<u}=y_{<u}],
   \qquad \cL(y)=\{u:\pi_u(y)\ge W^{-2}\}.
\]
Here $Y_{<u}$ includes the blanks at \emph{all} earlier probes. Both parties use this conditional probability even though they may have more information. In particular we do not condition on the public sampling coins or the additional messages below. After fixing the exterior, the probabilities are finite sums over tables and coins. Use zero for a null prefix. A published probe has $\pi_u=0$, since $\cI$ records the publications. So $\cL(y)$, and the set $\cM$ below, contain only unpublished probes. By independence of the current sampling coin,
\begin{equation}\label{eq:predict}
             \Pr[Y_u\ne\text{blank}\mid\cI,Y_{<u}]=p\pi_u(Y).
\end{equation}

\begin{lemma}[Covering the likely lists]\label{lem:cover}
Put $S=k/W^{12}$, $b=U^2 S$ and $b'=U^2 k/W$. Before drawing the sample, Alice can specify a set $\cM$ of at most $kW^{37}$ probes using at most $(b+1)W^{11}$ bits. She can then use $b+b'$ bits to send $Y$ and the set
\[
                    \cF=(P\cap\cL(Y))\setminus\cM .
\]
For each fixed $\cI$ on which the epoch did not abort, the probability of failure over $X$ and the sampling coins is at most $e^{-(S+1)/4}+2^{b-k}$.
\end{lemma}

\begin{proof}
Call $y$ likely if it has at most $S$ nonblanks and
$\Pr[Y=y\mid\cI]\ge 2^{-k}$. Each blank on $\cL(y)$ contributes a factor at most $1-p/W^2$ to this probability, by \eqref{eq:predict}. Thus
\[
        \abs{\cL(y)}\le S+\frac{k\ln 2}{p/W^2}\le kW^{26}.
\]
Start with $\cM=\emptyset$. While some likely $y$ has more than $k/W$ positives on $\cL(y)$ outside $\cM$, Alice sends a description of $y$ and adds all of $\cL(y)$ to $\cM$. The description specifies each nonblank by its position and word. Bob recovers the list $\cL(y)$ using $\cI$ alone in addition to $y$. We use the same conditional law throughout. A candidate $y$ can come from a different table with the same $\cI$.

Each addition covers more than $k/W$ new positives. By \eqref{eq:positive} there are at most $W^{11}$ additions. Thus $\abs{\cM}\le kW^{37}$. Fix a tie-breaking rule, so $\cM$ depends only on $\cH$. For every likely realization of $Y$, the set $\cF$ has size at most $k/W$.

A position and a word, or an empty record, fit in $U^2$ bits since they take $O(w+\log T)$ bits. Thus $b$ bits describe any list with at most $S$ nonblanks. Allow one extra bit for each of the $W^{11}$ possible additions to indicate whether it was used. The same encoding takes $b$ bits for $Y$ and $b'$ bits for the positions in $\cF$.

Finally, at fixed history the number of sampled positives has mean at most $pkW^{10}=S/W^2$. By the binomial tail bound the probability of at least $S+1$ hits is at most $(e/W^2)^{S+1}\le e^{-(S+1)/4}$. For fixed $\cI$, there are at most $2^b$ short lists. Those of conditional probability less than $2^{-k}$ have total probability at most $2^{b-k}$. This last estimate averages over $X$ given $\cI$.
\end{proof}

\noindent Call it an \emph{overflow} if $Y$ is not likely. On overflow send an abort code. Pad the entire message to $k$ bits. In the analysis we first use $Y$ and $\cF$ without the overflow test. This keeps the decision whether $u\in\cF$ a function of $\cH$ and $Y_{<u}$.

\paragraph{Alice's message.}
For the chosen epoch Alice sends all four parts of her message before the batch is revealed.
\begin{enumerate}[nosep]
  \item an abort bit, the final registers and the old words with their addresses in $R_i$, using $O(w(1+k/W))$ bits (\cref{sec:epoch}),
  \item the published probes and their words, using $O(wk/W)$ bits,
  \item the descriptions defining $\cM$, using $(b+1)W^{11}$ bits,
  \item $Y$ and $\cF$, or an overflow code, using $1+b+b'$ bits.
\end{enumerate}
Since $bW^{11}=b'=k/U^{14}$, each part is $o(k)$. The padded message has exactly $k$ bits.

\subsection{How often does a query use the cover?}\label{sec:charge}

Call a probe \emph{marked} if it is in $\cM$. Let $a_i(q)$ count the marked or positive probes on the actual truncated query, counting their union once and using zero on epoch abort. At fixed history, the marks of frequency below $W^{-40}/k_i$ contribute at most $\abs{\cM}W^{-40}/k_i\le W^{-3}$ in expectation over $q$. All remaining marks have frequency in
\[
                      [W^{-40}/k_i,W^2/k_i).
\]
These intervals are disjoint over the epochs since $k_{i+1}/k_i=W^{64}$. The same probe has the same frequency in every epoch. So each probe of the query is a mark of frequency at least $W^{-40}/k_i$ in at most one epoch, and since the $C_i$'s are disjoint it is positive in at most one epoch. Thus
\begin{equation}\label{eq:charge}
               \sum_{i=1}^{\ell}\E a_i(q)\le 2T_*+\ell/W^3 .
\end{equation}

Average also over the history. For $r=k/W^{14}$ as in \cref{sec:butterfly}, take
\begin{equation}\label{eq:budget}
           h=\lfloor 64T/\ell\rfloor+1,\qquad A=rh .
\end{equation}
Since $2T_*\le T/K$ and $64T\le\ell h$, the right-hand side of \eqref{eq:charge} is at most $\ell h/(8K)$ for large $n$. Choose a single epoch $i$ of at most average expected cost, independently of the realized history. Then $\Pr[a_i(q)>h]\le1/(8K)$ by Markov's inequality.

Call a query \emph{good} if it is fast, the chosen epoch does not abort and $a_i(q)\le h$. Recall that the fixed tape gives a fast query with probability at least $1/K$. Subtracting the two failure probabilities shows that a query is good with probability at least $3/(4K)$. Fix an exterior for which the probability over $X$ and $q$ is at least this large. We keep this exterior fixed for the rest of the proof. The hidden table $X$ is still uniform, and goodness is determined by $X$ and $q$ before the sample is drawn.

\section{Simulating the queries}\label{sec:verify}

It remains to give Bob's side of the protocol. \Cref{lem:cancel} shows that his estimator before truncation and the overflow test has the correct expectation, and \cref{lem:weights} shows that we may drop the branches with many negative corrections. The resulting protocol has a large correlation with $\chi_X(\vq)$ on disjoint batches if queries are fast, which contradicts \cref{lem:butterfly}.

Bob receives $r$ independent queries $\vq$, and runs each on its own copy of the memory at the stop. He processes the probes in the order used to define $Y$. This is possible since, on a given branch, the address of the $j$th fetch of each query is known once the replies to its first $j-1$ fetches are fixed. Whenever several queries make the same probe $u=(j,a)$, all of them get the same reply. This is one \emph{step} of the simulation. Along any branch there are at most $rT_*\le rT$ steps, and the coin of a probe is used at most once.

\paragraph{What we want to compute.}
Run the batch with the true words, charging one unit for each distinct marked or positive probe. Give value zero on an epoch abort, if the cost exceeds $A$, or if any query fails to answer within $T_*$ fetches. Otherwise take the product of the answer signs with the known exterior contributions removed. Denote this value by $F(\cH,\vq)$. By exactness,
\begin{equation}\label{eq:target}
    F(\cH,\vq)\chi_X(\vq)\in\{0,1\},
    \qquad F(\cH,\vq)\chi_X(\vq)=1\quad\text{if all queries are good}.
\end{equation}
Indeed, if all queries are good, the cost of the batch is at most $\sum_t a_i(q_t)\le rh=A$. Bob cannot compute $F$, but he can compute a signed estimator for it.

\begin{Protocol}
Alice sends the records of \cref{sec:epoch,sec:cover} before seeing $\vq$. Bob starts with coefficient one and budget $A$. Each query has a cap of $T_*$ fetches, including published ones. At a probe $u$ he applies the first applicable rule.
\begin{enumerate}[leftmargin=0pt,itemindent=*,itemsep=3pt]
  \item \emph{Published.} Use the published word.
  \item \emph{Marked or in $\cF$.} Require $u$ to be sampled. On a miss discard the branch. On a hit use the true word, charge one unit and multiply the coefficient by $1/p$.
  \item \emph{Otherwise.} If $Y_u$ is blank, use the old word. If $Y_u$ is nonblank, split the branch in two.
    \begin{itemize}[nosep]
      \item Use the sampled word, charge one unit and multiply by $1/p$.
      \item Use the old word, charge nothing and multiply by $1-1/p$.
    \end{itemize}
\end{enumerate}
Discard a branch if it exceeds its budget or some query fails to answer within the cap. Multiply each remaining coefficient by the product of simulated signs with the known exterior contributions removed. Sum over the branches.
\caption{One-way simulation before truncating the negative corrections.}\label{prot:simulation}
\end{Protocol}

\noindent We call the last branch in Rule~3 a \emph{negative correction}. Let $\widehat F$ be the sum in \cref{prot:simulation}, computed from $Y$ and $\cF$ as defined in \cref{sec:cover}, whether or not the sample overflows. Let $\widehat F_{\mathrm{tr}}$ be the same sum after dropping each branch once it has made $2A$ negative corrections. Bob's actual output is
\[
            G=\widehat F_{\mathrm{tr}}\cdot\ind_{\{\text{no overflow}\}}.
\]
All three values are zero on epoch abort.

For a state $\sigma$ of the simulation just before a probe $u$ (the replies so far in every query and the remaining budget), let $\Phi_\cH(\sigma)$ be the value obtained by continuing from $\sigma$ with the true words, charging as in the definition of $F$. It is zero if the budget is exceeded or a query fails to answer within the cap. Note that $\Phi_\cH(\sigma)$ depends on the history and on $\sigma$ but not on the sample coins, and that $F(\cH,\vq)=\Phi_\cH(\sigma_0)$ for the initial state $\sigma_0$.

\begin{lemma}[Cancellation]\label{lem:cancel}
For every fixed history and batch, $\E[\widehat F\mid\cH,\vq]=F(\cH,\vq)$.
\end{lemma}

\begin{proof}
Fix $\cH$ and $\vq$. We show, by backward induction over the ordered probes, the following claim. For every probe $u$, every value of the coins before $u$ and every state $\sigma$ just before $u$, the part of $\widehat F$ generated from $\sigma$ with coefficient one has conditional expectation $\Phi_\cH(\sigma)$ given those coins. This holds even if $\sigma$ was reached through wrong replies. The lemma is the case of the first probe.

The rule applied at $u$ depends on $\cH$ and the coins before $u$ only. Indeed the marks depend on $\cH$ alone, and $u\in\cF$ holds iff $u\in P$, $u\notin\cM$ and $\pi_u(Y)\ge W^{-2}$, where $\pi_u(Y)$ depends on $Y_{<u}$. So the coin of $u$ is independent of everything that decides the rule. Rule~1 uses the true word at no charge. Under Rule~2 a hit has probability $p$, and on a hit Bob knows the true word, which is $Y_u$ or, if $Y_u$ is blank, the old word. So the expectation is $p\cdot\frac1p$ times the value after the true word and one unit of charge. This is $\Phi_\cH(\sigma)$, since $u$ is marked or positive. Under Rule~3 a probe that is not positive has blank $Y_u$ and a correct old word, and is not charged in $\Phi$. For a positive probe in Rule~3 let $F_0$ be $\Phi_\cH$ after the old word at no charge and $F_1$ be $\Phi_\cH$ after the true word and one unit of charge. Since $\Phi_\cH$ does not depend on the coins, the old-word continuation has the same value $F_0$ whether or not $u$ was sampled, although the later rules may differ. By induction the expected value is
\[
       (1-p)F_0+p\left(\frac{1}{p}F_1+
                                \left(1-\frac1p\right)F_0\right)=F_1=\Phi_\cH(\sigma).
\]
When the budget is exhausted, $F_1=0$ and the two old-word terms cancel.
\end{proof}

\subsection{How many corrections suffice?}\label{sec:weights}

For a terminal branch $b$ of $\widehat F$ that is not discarded, let $c_b$ be its coefficient, $a_b$ the number of units charged, and $s_b$ the number of negative corrections. For weights $\lambda,\mu>0$ put
\[
                       Z(\lambda,\mu)=\sum_b \abs{c_b}\lambda^{a_b}\mu^{s_b}.
\]
Discarding a branch only removes nonnegative terms from $Z$. Call a probe \emph{unchanged} if it is neither published nor positive.

\begin{lemma}[Few negative corrections]\label{lem:weights}
For every fixed exterior and every fixed batch, $\E Z(1/W,W)\le e^{2rT/W}$, where the expectation is over the hidden table $X$ and the public sample.
\end{lemma}

\begin{proof}
Every charged step multiplies the branch weight by $1/(pW)$. A negative correction multiplies it by $W(1/p-1)\le W/p$. All other surviving steps have multiplier one.

\emph{Step 1: removing the unchanged coins.} Fix $\cH$ and $Y$. The coins of unchanged probes remain independent, since $Y$ only records positives. The choice of rule at a given state is fixed by $\cH$ and $Y$. These coins only decide whether a branch is discarded under Rule~2. Along a branch these probes are distinct, so a branch with $m$ such tests survives them with probability $p^m$ and is charged at each of them. Averaging over these coins therefore multiplies its weight by $p^m/(pW)^m=W^{-m}\le1$. By linearity the same holds for the sum over branches, even when different branches use the same coin. For an upper bound we may therefore replace Rule~2 at an unchanged probe by the old word with multiplier one and no charge. The resulting sum $Z'$ satisfies $\E[Z(1/W,W)\mid\cH,Y]\le Z'$.

\emph{Step 2: an enlarged sum.} We would now like to use \eqref{eq:predict}. The marks depend on $\cH$, and the flags in $\cF$ depend on both $\cH$ and $Y$. Conditioning on either can change the prediction. So we bound $Z'$ by a sum $Z''$ that ignores marks, flags and the budget. Keep publications and the cap $T_*$ as before. At an unpublished probe with a blank, $Z''$ uses the old word with multiplier one. At a nonblank, it allows the sampled word with multiplier $1/(pW)$ and, only if $\pi_u(Y)<W^{-2}$, also the old word with multiplier $W/p$. Every branch of $Z'$ is a branch of $Z''$ with at least the same weight. Indeed, after Step~1 a blank at an unpublished probe leads to the old word or is discarded. A nonblank under Rule~2, or the charged branch of Rule~3, has multiplier $1/(pW)$. A negative correction occurs at a sampled positive outside $\cM\cup\cF$, so $u\notin\cL(Y)$ and $\pi_u(Y)<W^{-2}$.

\emph{Step 3: averaging.} The sum $Z''$ is generated from $\cI$, the batch and the successive entries of $Y$ alone. Thus, just before $u$, the branches that request $u$ and their weights are determined by $\cI$, $Y_{<u}$ and the batch, even on incorrect paths. By \eqref{eq:predict}, the expected sum of child multipliers at a requested probe is at most
\[
       1-p\pi_u(Y)+p\pi_u(Y)\left(\frac1{pW}
           +\ind_{\{\pi_u(Y)<W^{-2}\}}\frac Wp\right)
         \le 1+\frac2W .
\]
Divide the weight of each branch by $(1+2/W)^j$ after it has made $j$ requests. Then the expected total normalized weight never increases as we expose $Y$ in order. Since $j\le rT$, we get $\E Z''\le(1+2/W)^{rT}\le e^{2rT/W}$.
\end{proof}

\begin{corollary}[Simulation]\label{cor:simulation}
The $k$-bit protocol has $\abs{G}\le W^{75A}$. For every fixed exterior and every fixed batch,
\[
                  \E_{\cH}\abs{\E[G\mid\cH,\vq]-F(\cH,\vq)}
                         \le W^{-A/2},
\]
where the outer expectation is over the histories $\cH$ with this exterior.
\end{corollary}

\begin{proof}
For the magnitude, note that $Z(p/W,p/W)\le1$ deterministically: a charged step or a negative correction has weighted multiplier at most $1/W$ in absolute value, a split has two such children of total at most $2/W$, and every other step has one child of multiplier one. A retained branch has $a_b\le A$ and $s_b<2A$. So the sum of absolute coefficients in $\widehat F_{\mathrm{tr}}$ is at most
\[
              (W/p)^{3A} Z(p/W,p/W)\le W^{75A}.
\]
A branch dropped by truncation has $s_b\ge2A$ and $a_b\le A$, so its weight in $Z(1/W,W)$ is at least $W^A$ times its absolute coefficient. Hence $\abs{\widehat F-\widehat F_{\mathrm{tr}}}\le W^{-A}Z(1/W,W)$. By \cref{lem:cancel,lem:weights}, the error is at most
\[
       W^{-A}e^{2rT/W}+W^{75A}\Pr[\text{overflow}]
       \le W^{-A}(2^r+1).
\]
Indeed, $e^{2T/W}\le2$ for large $n$. Also $S/r=W^2$ and $h\log W=o(W^2)$, so \cref{lem:cover} gives $\Pr[\text{overflow}]\le W^{-76A}$. Since $A\ge r\ge1$, the last bound is at most $W^{-A/2}$ for large $W$.
\end{proof}

\Needspace{14\baselineskip}
\begin{proof}[Proof of \cref{thm:dist}]
Write $\eta=1/(4K)$. A random query is good with probability at least $3\eta$. Hence for at least an $\eta$ fraction of the tables $X$, the good queries have measure at least $2\eta$. By \eqref{eq:dense}, on each such table a batch is disjoint and all its queries are good with probability at least $\eta^r$. The product in \eqref{eq:target} is one on this event and nonnegative everywhere. Thus
\[
        \E\big[\ind_{\mathcal D}F\chi_X(\vq)\big]\ge\eta^{r+1}.
\]

Replacing $F$ by $G$ costs at most $W^{-A}(2^r+1)\le 2(2/W)^r$ by the proof of \cref{cor:simulation}. For the upper bound, fix the public coins. Alice's entire message fits in $k$ bits. We have fixed only the exterior and the public coins, so $X$ is uniform even though Alice's message depends on $X$. For each message Bob's output is a function of the batch alone. Use zero for malformed messages and enforce the magnitude bound. Applying \cref{lem:butterfly} with $\Gamma=W^{75A}$ and averaging over the coins gives
\[
        \eta^{r+1}
           \le 2^r W^{75rh-rd/4}+2(2/W)^r.
\]
If $75h<d/4$, then $75h\le d/4-1$ since $d$ is a multiple of eight. The right-hand side is at most $3(2/W)^r\le(6/W)^r<\eta^{2r}\le\eta^{r+1}$, since $W=U^{16}>96K^2$ by $K\le U$. Thus
\[
          \ell\le d/4\le 75h\le75(64T/\ell+1).
\]
For $\ell\ge150$ this implies $\ell^2\le 9600T$, contradicting $T=\lfloor\ell^2/30000\rfloor$. Hence a query is fast with probability less than $2/K<\xi$. Taking $c>0$ small enough that $cD^2\le T_*$ for all sufficiently large $n$ proves the theorem.
\end{proof}

\section{Lean formalization}\label{sec:lean}

The file \texttt{RangeParityV6.lean} proves \cref{thm:main,thm:dist} and \cref{cor:parity,cor:others,cor:flat}. It starts from finite adaptive read and write trees and assumes that the relevant statistics are integrable. \Cref{sec:model} explains this reduction, which is not formalized. As in the paper, \cref{thm:dist,cor:flat} count distinct initial reads, and the expected bounds count all probes. A second file, \texttt{StatementChecks.lean}, proves that the hypotheses of these results can be met, that the answer in the formal version of \cref{thm:main} is the parity of the current labels, as in \cref{prob:path}, and that the bound in \cref{thm:main} is tight. Both files are available at \url{https://github.com/youngkunko/dynamic-range-parity-lean}.

The formal proof starts with range parity. It proves \cref{cor:flat} in \texttt{Audit.\allowbreak flat\_tail} and deduces \cref{cor:parity} in \texttt{Audit.\allowbreak main\_from\_tail}. The reduction of \cref{lem:points} is \texttt{RangeParity.\allowbreak RankCompression.\allowbreak compressed\_dominance}. The converse in \cref{sec:red-parity} then gives \cref{thm:dist} in \texttt{ButterflyLB.\allowbreak path\_tail}, recovering each update from its first point and the query from $\phi(q)$. Taking $\xi=1/2$ gives \cref{thm:main} in \texttt{ButterflyLB.\allowbreak path\_main}. \Cref{lem:butterfly,lem:cover,lem:cancel,lem:weights} and \cref{cor:simulation} also have counterparts in the file, which match up to how they are split and stated.

\Cref{cor:others}(i) is \texttt{StabbingLB.\allowbreak stabbing}, whose proof follows \cref{sec:red-stabbing}. For parts~(ii) and~(iii), \texttt{SelectionLB.\allowbreak prefix\_selection} and \texttt{SelectionLB.\allowbreak range\_median} give the bounds for queries that return the parity of the index, and the versions with suffix \texttt{\_index} give them for the full index. These two parts do not follow \cref{sec:red-selection}. Lean reduces directly from the expected bound for range parity, \texttt{Audit.\allowbreak flat\_lower\_bound}, on a grid of side $m=\lfloor n^{1/3}\rfloor$. The first coordinates of the inserted points are distinct, so one array slot per column suffices. The slots follow $m+1$ blocks of $m+1$ markers, with values $z(m+2)+g+1$ for $0\le z,g\le m$, and a point $(a,b)$ writes $(m-b+1)(m+2)$ into slot $a$. If the query $(x,y)$ dominates $s$ points, exactly $x-s$ of the slots up to slot $x$ lie below block $m-y$. So the entry of rank $(m-y)(m+1)+x+1$ in the prefix ending at slot $x$ is marker $s$ of block $m-y$, and its index gives the parity of $s$. For the median Lean uses the padding of \cref{sec:red-selection}.

The array starts at zero, so the markers are written by updates. Lean fixes a sequence of updates that reaches the required array and whose expected work, minus $w^C$ times its length, is within one of the supremum over all such sequences. After it, $u$ writes followed by $u$ writes that restore the array cost at most $2uw^C+1$ probes in expectation. This sequence depends on the data structure and the law of its tape, but not on the input or on the tape itself. So for parts~(ii) and~(iii) the formal statements bound the worst-case expected query time and assume correctness and the amortized bound for every finite update sequence. They do not give a fixed hard distribution.

\section*{Statement on the use of AI}\label{sec:ai}
\addcontentsline{toc}{section}{Statement on the use of AI}

ChatGPT Astra 6.3 generated the proofs in this paper under sustained and substantive intellectual direction from the author. The author posed the problem, supplied unpublished work on 2.5-round communication games, proposed extensions of the communication framework, identified limitations of intermediate arguments, and repeatedly redirected the proof search. Several of these interventions concerned specific technical aspects of the argument, including the reversal of the roles of Alice and Bob, the adaptive structure of query trees, and the information carried by probe replies. The resulting proof emerged through an extended sequence of technical exchanges between the author and ChatGPT.

The author also used Claude (Anthropic, Opus 5.5 and 5.6) to review successive drafts, revise the exposition, write the reductions for \cref{cor:others}, and check the final argument. The author takes full responsibility for the correctness of the paper.

ChatGPT also produced the Lean file accompanying this paper, reusing the machine model, geometric reduction and counting lemmas from the earlier $5/3$ development. The manuscript and formalization were revised together to specify the same input distribution. Claude compiled the Lean file, compared its statements with those of the paper, and wrote a second file, \texttt{StatementChecks.lean} (\cref{sec:lean}).
\begin{enumerate}[leftmargin=*,itemsep=3pt]
  \item Yingchareonthawornchai and Zuzic~\cite{yingchareonthawornchai_constant-time_2026} resolved the question of deterministic dynamic dictionaries, the first problem on Thorup's list~\cite{thorup_mihai_2013}. The author explored improvements to their bounds with ChatGPT, which led to an unpublished draft with upper and lower bounds both near $\log\log n$ in the cell-probe model. The best bounds we are aware of are due to Hu, J.~Kuszmaul, W.~Kuszmaul, and Liang~\cite{hu_nearly_2026}, and we make no claim on that problem here. This exploration encouraged the author to pursue Problem~4.

  \item In a new conversation on December~13, the author asked ChatGPT to resolve dynamic 2D range parity. Its first response proposed a proof of $t_q=\Omega(D^{5/3})$. A subsequent \href{https://github.com/youngkunko/AI-Generated-Proofs/tree/main/range-parity-lean}{Lean formalization} in the author's repository treats a finite version of the $5/3$ bound.

  \item The author suggested that Bob simulate the query after its index is revealed, reversing the roles in the author's 2.5-round game~\cite{ko_omega_2026}. With further guidance, ChatGPT obtained $t_q=\Omega(D^{7/4})$. Several subsequent attempts to improve the exponent by varying the sampling probabilities stalled at $7/4$.

  \item The $7/4$ argument already used batches of queries, following Larsen, Weinstein, and Yu~\cite{larsen_crossing_2020}. Claude suggested exploiting overlap within a batch to share the cost of verification. The author relayed this suggestion to ChatGPT. In the resulting proof Bob simulates the queries jointly. Whenever several queries make their $j$th fetch at the same address $a$, Bob makes one decision for the pair $(j,a)$ and charges it at most once on each branch.

  \item The idea of cancelling wrong replies came up in earlier discussions with ChatGPT on extending the 2.5-round game. Under the author's further direction, ChatGPT then developed the signed correction by the difference of two continuations, the cover of likely lists, and the truncation of negative corrections used in \cref{sec:cover,sec:verify}. The author would welcome pointers to earlier uses of similar ideas.
\end{enumerate}

\begingroup
\small
\bibliographystyle{alpha}
\bibliography{range-parity}
\endgroup

\clearpage
\appendix

\section{Reductions}\label{sec:corollaries}

The reductions behind \cref{cor:parity,cor:others} are well known, and we include them for completeness. They follow Larsen, Weinstein, and Yu~\cite[Section~7]{larsen_crossing_2020}, and the correspondence between butterfly edges and rectangles is due to \Patrascu~\cite{patrascu_unifying_2011}. The main difference is that a label may change many times in our distribution, so a reduction must be able to update it repeatedly. For example, range selection and range median use two array entries per edge, and changing the label swaps them. We compare each reduction with theirs at the end of this appendix. We keep the parameters $B$, $L$ and $N$ of \cref{sec:dist}.

All the reductions have the same shape. From a data structure for the target problem with $t_u\le w^C$ we build a data structure for \cref{prob:path}, or for range parity, that is correct on the support of the distribution of \cref{sec:dist}. It makes at most $8NLw^C$ probes in expectation on the uninterrupted stream, and it answers the query with the probes of one target query. \Cref{thm:dist} with $\xi=1/2$ then gives the bound, as in the proof of \cref{thm:main}.

\paragraph{Edges and rectangles.}
Identify the strings in $[B]^L$ in lexicographic order with the integers from $0$ to $B^L-1$. The strings with a given prefix form an interval. Thus the queries whose path uses a particular edge $e$ form a product of two intervals~\cite{patrascu_unifying_2011}, which we write as
\[
                  [a_e,b_e)\times[a'_e,b'_e)\subseteq[0,B^L)^2 .
\]

\subsection{Range parity}\label{sec:red-parity}

\begin{lemma}[From edges to points]\label{lem:points}
Let $e_1,\ldots,e_s$ be a sequence of edges. For $t\in[s]$ and $\beta\in\{0,1\}$ there is a list $P_t(\beta)$ of four points in $[8s+1]^2$, and for each query $q$ there is a point $\phi(q)\in[8s+1]^2$, depending only on the sequence of edges, with the following properties for all bits $\beta_1,\ldots,\beta_s$.
\begin{enumerate}[nosep,label=(\roman*)]
  \item The $4s$ points in $P_1(\beta_1),\ldots,P_s(\beta_s)$ are distinct.
  \item Let $t\le s$, and add $\beta_1,\ldots,\beta_t$ to the labels of $e_1,\ldots,e_t$, starting from zero labels. The answer to $q$ is the parity of the number of points in $P_1(\beta_1),\ldots,P_t(\beta_t)$ dominated by $\phi(q)$.
\end{enumerate}
\end{lemma}

\begin{proof}
For an update of $e$ with bit one, take in order the four corners
\[
             (a_e,a'_e),\quad (a_e,b'_e),\quad (b_e,a'_e),\quad (b_e,b'_e).
\]
The number of these points dominated by $q$ is odd exactly when $q$ lies in the rectangle of $e$, that is, when its path uses $e$. For bit zero, take four copies of $(B^L,B^L)$, which no query dominates. Summing over the updates gives~(ii), but the points need not be distinct and their coordinates are too large.

There are $m=4s$ positions in the list of all points. To make the points distinct, replace each coordinate $z$ at position $j\in[m]$ by $mz+j$, and each query coordinate $x$ by $m(x+1)$. This preserves dominance since $mz+j\le m(x+1)$ iff $z\le x$.

Finally compress each axis separately. Let $S$ be the set of point coordinates on that axis in the two lists obtained by setting all bits to zero and all bits to one. Every possible point coordinate belongs to $S$. Replace each point and query coordinate $z$ by
\[
                       1+\abs{\{u\in S:u\le z\}}.
\]
For $u\in S$, the rank of $u$ is at most the rank of $z$ iff $u\le z$. Hence distinctness and dominance are preserved. We use at most $2m+1=8s+1$ coordinates.
\end{proof}

\noindent Apply the lemma to the $s=2NL$ edges of the uninterrupted stream. By the choice of $N$ we have $8s+1=16NL+1\le n$, so all points lie in $[n]^2$. If we replace each update by the insertion of its four points, and the query $q$ by the dominance query at $\phi(q)$, the distribution of \cref{sec:dist} becomes a distribution on $4\tau L$ distinct insertions followed by one dominance query.

\begin{corollary}[Distributional bound for range parity]\label{cor:flat}
\Cref{thm:dist} holds for data structures for range parity on this distribution, if the expected total number of probes for the $8NL$ insertions on the uninterrupted stream is at most $8NLw^C$.
\end{corollary}

\begin{proof}
Given such a data structure, we build one for \cref{prob:path}. Keep the number $t$ of updates so far in $O(1)$ words of registers. The edges $e_t$ are fixed in advance, and computation is free. On the $t$th update, with bit $\beta$, insert the points of $P_t(\beta)$. On a query $q$, ask for the parity of the points dominated by $\phi(q)$. By \cref{lem:points} the answers agree. The probes are the same, so \cref{thm:dist} applies.
\end{proof}

\begin{proof}[Proof of \cref{cor:parity}]
If $t_u\le w^C$, the $8NL$ insertions take at most $8NLw^C$ probes in expectation. Apply \cref{cor:flat} with $\xi=1/2$ and argue as for \cref{thm:main}.
\end{proof}

\paragraph{The converse.}
On this distribution the two problems are in fact equivalent. Suppose we have a data structure for \cref{prob:path}, and are given the insertions of \cref{cor:flat}. The compression in \cref{lem:points} is strictly increasing on $S$, so the first coordinate of a point determines the value $mz+j$ it had before compression. The residue modulo $m$ gives the position $j\in[m]$ of the point, hence the update number $t$ and the edge $e_t$. The first point of $P_t(\beta)$ reveals $\beta$, since its first coordinate comes from $a_e<B^L$ if $\beta=1$ and from $B^L$ if $\beta=0$. So we can perform the update at the first of the four insertions and do nothing at the other three. The map $\phi$ is injective, since every edge of the butterfly of depth $L$ occurs in the stream and hence every value in $\{1,\ldots,B^L-1\}$ occurs as some $a_e$ and as some $a'_e$. So we can also recover $q$ from $\phi(q)$. The probes are again the same. Therefore \cref{cor:flat} also implies \cref{thm:dist}. The Lean proof uses this direction (\cref{sec:lean}).

\subsection{Rectangle stabbing}\label{sec:red-stabbing}

\begin{proof}[Proof of \cref{cor:others}(i)]
Given a point $(x,y)$ to insert in \cref{cor:parity}, insert the rectangle $[x,n]\times[y,n]$. A query point lies in this rectangle iff it dominates $(x,y)$. Distinct points give distinct rectangles. So a data structure for stabbing parity solves the instances of \cref{cor:parity} with the same number of updates and the same probes.
\end{proof}

\subsection{Range selection and range median}\label{sec:red-selection}

\begin{proof}[Proof of \cref{cor:others}(ii) and (iii)]
Let $X_e$ be the current label of an edge $e$, and let $E$ be the total number of edges. A query $(x,y)$ uses exactly
\[
        \Delta=\sum_{d=1}^{L}d=\frac{L(L+1)}2
\]
edges. We want the parity of $\sigma=\sigma(x,y)$, the number of these edges with label one. Clearly $0\le \sigma\le\Delta$.

\emph{The array.} The first $B^L(\Delta+1)$ entries are \emph{markers}, which never change. For $0\le z<B^L$ and $0\le g\le\Delta$, put
\[
      A[z(\Delta+1)+g]=z(\Delta+2)+g+1 .
\]
The markers are distinct, and those with the same $z$ form \emph{block} $z$. After the markers there are two \emph{slots} for every edge $e$, one at coordinate $a_e$ and one at coordinate $b_e$. The slots are arranged by nondecreasing coordinate, with ties broken in a fixed way. Their contents are
\[
\begin{array}{c|cc}
        & \text{slot at } a_e & \text{slot at } b_e\\ \hline
 X_e=1  & a'_e(\Delta+2) & b'_e(\Delta+2)\\
 X_e=0  & b'_e(\Delta+2) & a'_e(\Delta+2)
\end{array}
\]
So flipping a label swaps the contents of two slots. The length of the array is
\[
      \Lambda=B^L(\Delta+1)+2E .
\]

\emph{The query.} Given $(x,y)$, take the prefix of $A$ consisting of the markers and the slots with coordinate at most $x$. A slot with content $z(\Delta+2)$ is smaller than every marker of block $y$ if $z\le y$, and larger than all of them otherwise. Write $\ind[\cdot]$ for the indicator of a condition. By the table, edge $e$ contributes to the prefix
\[
   \ind[x\ge a_e]\,\ind[y\ge b'_e]+\ind[x\ge b_e]\,\ind[y\ge a'_e]
   +X_e\big(\ind[x\ge a_e]-\ind[x\ge b_e]\big)\big(\ind[y\ge a'_e]-\ind[y\ge b'_e]\big)
\]
slots smaller than block $y$. The last product is one if $(x,y)\in[a_e,b_e)\times[a'_e,b'_e)$ and zero otherwise. Let $\gamma$ be the sum over $e$ of the first two terms. It does not depend on the labels. Hence exactly $y(\Delta+1)+\gamma+\sigma$ entries of the prefix are smaller than block $y$, and no other entry of the prefix lies between two markers of the block. Ask for the entry of rank
\[
                 \kappa=y(\Delta+1)+\gamma+\Delta+1 .
\]
Since $0\le \sigma\le\Delta$, this is the marker of block $y$ with $g=\Delta-\sigma$. Its value occurs only once, so the way ties are broken is irrelevant. The returned index is
\begin{equation}\label{eq:index}
                     y(\Delta+1)+\Delta-\sigma ,
\end{equation}
and its parity determines the parity of $\sigma$. The prefix and $\kappa$ depend only on $(x,y)$, so computing them is free.

\emph{Updates.} We are given a data structure for range selection on arrays of length $n$ and build one for \cref{prob:path}. Starting from the all-zero array, write the markers and the slots for zero labels as a fixed prefix of the array updates. Keep the label of every edge in a separate cell, in an address range disjoint from that of the selection structure. To add a bit to $X_e$, read and rewrite this cell and write the two slots of $e$ according to the new label. This works no matter how often an edge is updated.

\emph{Size and work.} Since $L\le U$, $B=U^{128}$ and $E\le 2LB^{L+1}$, we get $4\Lambda\le B^{L+2}\le N\le n$ for large $n$, so the array fits. All entries are at most $B^L(\Delta+2)\le n$. On the uninterrupted stream there are at most $\Lambda+4NL\le5NL$ array writes, including the initial ones. By the amortized guarantee, their expected total cost is at most $5NLt_u$. The label cells cost $4NL$ more probes. The total is at most $5NLw^C+4NL\le8NLw^C$ for large $n$. A query costs the same number of probes as the selection query. So \cref{thm:dist} with $\xi=1/2$ proves~(ii).

\emph{Median.} Put $2\Lambda$ entries equal to $0$ and then $\Lambda$ entries equal to $B^L(\Delta+2)+1$ in front of the array above. The new array has length $4\Lambda\le n$. Its entries in the first two groups never change, and are respectively smaller and larger than every marker. Consider a prefix query of length $\lambda$ and rank $\kappa$ as above, with $1\le \kappa\le\lambda\le \Lambda$, and put
\[
                 \theta=\Lambda+\lambda-2\kappa,\qquad 0\le \theta\le 2\Lambda .
\]
Ask for the median of the range formed by the last $\theta$ zeros, the $\Lambda$ large entries, and the prefix. The range has length $\theta+\Lambda+\lambda=2(\Lambda+\lambda-\kappa)$, so its median has rank $\Lambda+\lambda-\kappa=\theta+\kappa$. The $\theta$ zeros are smaller than the marker sought, and the $\Lambda$ large entries are larger. So the median is the same marker as before. Its index is $3\Lambda$ plus \eqref{eq:index}, which again gives the parity of $\sigma$. The initial writes are now at most $4\Lambda\le N$, so the same count of the work proves~(iii).
\end{proof}

\paragraph{Upper bounds.}
For each of these problems the optimal $\max\{t_u,t_q\}$ is $\Theta((\log n/\log\log n)^2)$ for zero error. For stabbing parity, replace a rectangle $[x_1,x_2]\times[y_1,y_2]$ by the four points with coordinates in $\{x_1,x_2+1\}\times\{y_1,y_2+1\}$. The rectangle contains $q$ iff $q$ dominates an odd number of them. After making the points distinct by appending a unique identifier to each coordinate, we can use the data structure of He and Munro~\cite{he_space_2014} for range counting. For range selection, and hence for the median, Brodal, Gfeller, J{\o}rgensen, and Sanders~\cite{brodal_towards_2011} maintain points in the plane under insertions and deletions and return the point with the $k$th smallest $y$-coordinate in a given $x$-range. Queries take $O((\log n/\log\log n)^2)$ time and updates take the same amortized time. Represent $A[i]$ by the point $(i,(A[i],i))$, with the pairs ordered lexicographically so that ties are broken by index. Overwriting an entry is then one deletion and one insertion.

\paragraph{Differences from the earlier reductions.}
The use of prefix selection and the blocks of $\Delta+1$ markers are from~\cite[Section~7]{larsen_crossing_2020}. Their reduction to rectangle parity inserts a rectangle when a label is set to one, which is correct since each label is set at most once. We insert one rectangle for each inserted point of \cref{cor:parity}, so repeated updates add up modulo two. For range selection they use four array entries per edge, one for each corner of its rectangle, and a sentinel value for the corners that are absent. Two entries per edge suffice here, and changing the label swaps them. For the median they refer to a reduction of J{\o}rgensen and Larsen~\cite{jorgensen_range_2011}, and we give a direct padding argument.

\end{document}